\documentclass[%
 reprint,
 superscriptaddress,
 amsmath,amssymb,
 aps,
 pra,
floatfix,
]{revtex4-2}
\usepackage{amsmath}
\usepackage{lipsum}

\usepackage{multirow}
\usepackage{graphicx}
\usepackage{dcolumn}
\usepackage{bm}
\usepackage[colorlinks,linkcolor=blue,citecolor = blue,urlcolor=blue]{hyperref}
\usepackage{booktabs}
\usepackage{csquotes}
\usepackage{abraces}

\usepackage{commath}
\usepackage{ulem}
\usepackage{braket}
\usepackage{color}
\usepackage{cleveref}
\usepackage{orcidlink}
\usepackage{array}
\usepackage{caption}

\usepackage{physics}
\usepackage{gensymb} %

\begin{document}

\title{Robust Quantum Communication with Energy-Time Entanglement}

\author{Markus Leipe\,\orcidlink{0009-0001-3820-5541}}
\email{markus.leipe@iof.fraunhofer.de}
\affiliation{Friedrich Schiller University Jena, Institute of Applied Physics, Abbe Center of Photonics, 07745 Jena, Germany}
\affiliation{Fraunhofer Institute for Applied Optics and Precision Engineering IOF, 07745 Jena, Germany}

\author{Manasa Vannadil Surendran\,\orcidlink{0009-0002-5162-4932}}
\affiliation{Friedrich Schiller University Jena, Institute of Applied Physics, Abbe Center of Photonics, 07745 Jena, Germany}
\affiliation{Fraunhofer Institute for Applied Optics and Precision Engineering IOF, 07745 Jena, Germany}

\author{Nicolas Tangarife Villamizar}
\affiliation{Fraunhofer Institute for Applied Optics and Precision Engineering IOF, 07745 Jena, Germany}

\author{Yugant Hadiyal}
\affiliation{Fraunhofer Institute for Applied Optics and Precision Engineering IOF, 07745 Jena, Germany}

\author{Sebastiano Cocchi\,\orcidlink{0000-0002-3246-549X}}
\affiliation{Friedrich Schiller University Jena, Institute of Applied Physics, Abbe Center of Photonics, 07745 Jena, Germany}

\author{Kaushik Joarder\,\orcidlink{0000-0003-0505-7068}}
\affiliation{Friedrich Schiller University Jena, Institute of Applied Physics, Abbe Center of Photonics, 07745 Jena, Germany}

\author{Carlos Sevilla-Gutiérrez\,\orcidlink{0000-0002-7107-5697}}
\affiliation{Friedrich Schiller University Jena, Institute of Applied Physics, Abbe Center of Photonics, 07745 Jena, Germany}
\affiliation{Fraunhofer Institute for Applied Optics and Precision Engineering IOF, 07745 Jena, Germany}

\author{Karin Burger}
\affiliation{Fraunhofer Institute for Applied Optics and Precision Engineering IOF, 07745 Jena, Germany}

\author{Carlos Andres Melo Luna\,\orcidlink{0000-0002-9204-7900}}
\affiliation{Fraunhofer Institute for Applied Optics and Precision Engineering IOF, 07745 Jena, Germany}

\author{Meritxell Cabrejo-Ponce\,\orcidlink{0000-0003-0451-3834}}
\email{meritxell.cabrejo@iof.fraunhofer.de}
\affiliation{Fraunhofer Institute for Applied Optics and Precision Engineering IOF, 07745 Jena, Germany}

\author{Fabian Steinlechner\,\orcidlink{0000-0003-0122-1182}} 
\email{fabian.steinlechner@uni-jena.de}
\affiliation{Friedrich Schiller University Jena, Institute of Applied Physics, Abbe Center of Photonics, 07745 Jena, Germany}
\affiliation{Fraunhofer Institute for Applied Optics and Precision Engineering IOF, 07745 Jena, Germany}
\date{\today}

\begin{abstract}
Scaling quantum networks requires protocols that tolerate environmental fluctuations with minimal alignment.  Polarization-based protocols require tracking of polarization transformations during transmission, whereas energy-time encodings require interferometric phase stabilization between distant parties. Reference-Frame-Independent Quantum Key Distribution relaxes this need for a shared reference frame, but has been mostly investigated in polarization or prepare-and-measure schemes. We extend it to energy-time entanglement analyzed entirely in the time domain, and demonstrate it on a deployed 1.7\,km free-space link. Our analyzer measures in two mutually unbiased time-superposition bases in a single interferometer, which eliminates remaining phase stabilization requirements in this protocol. We obtain quantum bit error rates of 4.9\% and asymptotic key rates of 4.76\,kbit/s in daylight. The correlation parameter $C$ stays at 0.9, under drift speeds of up to 0.29\,rad/s, higher than expected from Doppler-induced drifts in most satellite scenarios. This establishes energy-time entanglement as a practical alternative to polarization for satellite links and heterogeneous quantum networks.
\end{abstract}

\maketitle

\section{Introduction}
Entanglement is a fundamental resource of the quantum information age \cite{horodecki:09}, enabling applications in information processing \cite{raussendorf:01}, communication \cite{wehner:18}, and sensing \cite{giovannetti:04}. In particular, Quantum Key Distribution (QKD) enables generation of encryption keys, whose secrecy and correctness can be bounded from quantum-physical principles \cite{bennett:92,pirandola:20}. Recent years have seen substantial progress in terrestrial fiber networks \cite{alshowkan:21,fitzke:22, neumann:22, pelet:23} as well as hybrid and free-space networks \cite{avesani:21,krzic:23,goy:25,cocchi:25}, with the latter providing a  route for scaling communication towards intercontinental distances \cite{liao:18,yin:20}. Free-space channels introduce several additional challenges for successful key generation, such as increased and fluctuating loss from atmospheric turbulence, losses from gaussian beam diffraction, solar radiation-induced dark counts, and shifts in relative position and speed of sender and receiver, especially when using moving platforms \cite{vallone:16,pugh:17}.

Polarization encoding has been widely used in entanglement-based free-space demonstrations due to its robustness under free-space transmission and wavefront distortions \cite{avesani:21, krzic:23}. However, it is fundamentally limited to two-dimensional encoding and becomes more challenging in hybrid fiber-free-space networks, where active polarization compensation is necessary. Conversely, time encoding is a robust choice in fiber-based networks and enables higher-dimensional states' encoding \cite{islam:17, ikuta:22}. 
Previous extensions into free-space networks have been limited \cite{steinlechner:17,jin:19,bulla:23,bulla:23-2,dziwulska:26}, since state analysis in the time-superposition basis requires a known, fixed relative phase between the two communication parties. Interferometric stabilization poses a technological challenge in free-space links through turbulent atmosphere, for links with relative movement between sender and receiver, and particularly for the prospect of on-board state analysis in space.

These challenges can be mitigated through the use of Reference-Frame-Independent (RFI) QKD protocols \cite{Laing:2010, Yoon:2019,chen:20}. In RFI-QKD, the key is generated in a basis known to be invariant under the expected reference frame shifts, such as the arrival time for time-encoding. The security of the protocol is guaranteed through the measurement of a parameter $C$, derived from measurements in two complementary bases that may individually show drift. The parameter $C$ is constructed in a manner that is invariant under unitary rotations about the key-generating axis in the Bloch sphere picture -- such as varying interferometric phases for the temporal encoding. %
An important variant is the 6-4-state protocol, in which one party measures in three mutually unbiased bases (MUB), while the other party measures in only two. This approach is especially suited to space- or resource-constrained environments such as links from/to satellites or high-altitude platforms. The scheme has been experimentally demonstrated using polarization entanglement \cite{tannous:19}, and has been extended to a hybrid polarization-to-time-bin transformation for one of the photons \cite{Tannous:25}. The related prepare-and-measure four-state RFI protocol has been also demonstrated on hybrid links, further reducing analyzer requirements but employing active state preparation at the source \cite{chen:26,fan:26}. However, entanglement-based demonstrations under real-world link conditions are still lacking.

Here, we demonstrate entanglement-based 6-4-state RFI-QKD over a deployed heterogeneous free-space-to-fiber link, using fully passive analyzers. On the 6-state side, time-superposition analysis in the $X$ and $Y$ bases is performed using a single interferometer and polarization multiplexing. This common-path configuration ensures a fixed relative phase between polarizations and allows all time-superposition measurements to be performed without interferometric stabilization. This reduces the complexity for the processing of time-encoded quantum information to the same level as polarization encoding. 
We characterize the protocol under  natural as well as deliberately introduced drifts, on a heterogeneous link with a 1.7\,km metropolitan free-space segment and in daylight. We achieve a Quantum Bit Error Rate (QBER) of 4.9\% and an asymptotic secure key rate of 4.76\,kbit/s (finite size key rate of $3.45\,$kbit/s) at system losses of 13--18\,dB.  We also extend these studies to satellite scenarios, analyzing the tolerance against Doppler-induced phase shifts. 
Our results demonstrate the feasibility of temporal entanglement for future hybrid quantum networks based on both terrestrial fiber or free-space links.%

\section{Results}
\subsection{Theory and Protocol}
\label{sec:Theory and Protocol}
The entanglement-based RFI-QKD protocol is a tomographic scheme \cite{thinh:12} in which Alice and Bob, who share an entangled photon pair, measure their respective photon randomly in any of the mutually unbiased bases (MUBs). In two dimensions, these correspond to the Pauli bases $\{ X, Y, Z\}$. For key generation, they agree on a measurement basis in which the correlations are invariant for any change of reference frame. The remaining MUBs are used to evaluate a security parameter, commonly referred to as the $C$-parameter, which is also independent of reference frame variations. For energy-time entangled photons, the key-generation basis is the $Z$ basis, where we measure the time-of-arrival (TOA) of each photon. The $X$ and $Y$ bases, known as the superposition bases (TSUP), are used to construct the $C$-parameter. In this work, we adopt a simplified RFI protocol, where only one user measures in all three MUBs, while the other measures in only two MUBs, $\{X,Z\}$ \cite{tannous:19}. This approach reduces measurement complexity while still enabling the construction of the $C$-parameter, defined as 

\begin{equation}
\label{eq:theory_C}
    C = \sqrt{\expval{X_A \otimes X_B}^2 + \expval{X_A \otimes Y_B}^2}.
\end{equation}
Here, $\langle X_A \otimes Y_B\rangle$ denotes the expectation value of the joint measurement, with subscripts $A(B)$ denoting Alice's (Bob's) subsystem, applied to the input state $|\psi\rangle_{AB}$.
For simplicity, we consider the initial energy-time entangled state generated by the source to be pure: $|\psi\rangle_{AB}=\int f(t_i,t_j)|t_i\rangle_{A}\otimes|t_j\rangle_{B} dt_idt_j$, where $f(t_i,t_j)$ is the joint temporal amplitude, such that the normalization $\int|f(t_i,t_j)|^2dt_idt_j=1$ holds. 

To measure the effective dichotomic observables $X$ and $Y$, Alice and Bob implement Franson-type interference with unbalanced Mach-Zehnder interferometers (MZI) \cite{franson:89}. The $X$ operation is defined as $\mathcal{N}\int\{|t_{+}\rangle\langle t_{+}|-|t_{-}\rangle\langle t_{-}|\}~dt$, and the $Y$ operation as $\mathcal{N}\int\{|t_{r}\rangle\langle t_{r}|-|t_{l}\rangle\langle t_{l}|\}~dt$, where $|t_{\pm}\rangle=\{|t\rangle\pm|t-\tau_{A(B)}\rangle e^{-i\phi_{A(B)}}\}/\sqrt{2}$ and $|t_{r(l)}\rangle=\{|t\rangle\pm i|t-\tau_{A(B)}\rangle e^{-i\phi_{A(B)}}\}/\sqrt{2}$. Here, $\mathcal{N}$ is a normalization factor, and $\tau_A\approx\tau_B\approx\tau$ are the relative time delays introduced by the longer arm of the MZI at Alice (Bob). Without active stabilization, $\tau_{A(B)}$ fluctuate independently in each MZI, resulting in relative phase drifts $\phi_{A(B)}=\omega_{A(B)}\tau_{A(B)}$, where $\omega_{A(B)}$ is the central frequency of Alice's (Bob's) photon. 
For any choice of measurement basis ($X$ or $Y$), we denote the two possible outcomes as $+1$ and $-1$. Hence, $\langle X_A \otimes Y_B\rangle$ can be expressed in terms of joint probabilities as follows:
\begin{equation}
    \langle X_A \otimes Y_B\rangle=\frac{\sum_{i=j}P_{XY}(i,j)-\sum_{i\neq j}P_{XY}(i,j)}{\sum_{i=j}P_{XY}(i,j)+\sum_{i\neq j}P_{XY}(i,j)}
\end{equation}
Here, $P_{XY}(i,j)$ denotes the joint probability that Alice obtains the measurement outcome $i\in\{+1,-1\}$ in the $X$ basis, while Bob obtains the outcome $j\in\{+1,-1\}$ in the $Y$ basis within the chosen coincidence window. For an explicit construction of the joint probabilities from the continuous energy-time wavefunction and the Franson interferometer transformations, see Supplementary Note \ref{sec: Model considering experimental imperfections}. 

For an ideal scenario, the joint probabilities give $\langle X_A \otimes X_B\rangle=\cos(\phi)$ and $\langle X_A \otimes Y_B\rangle=\sin(\phi)$, where $\phi=\phi_A+\phi_B$ is the total phase accumulated across both interferometers. As a result, $C=1$ independent of $\phi$, provided $\phi$ is slowly varying such that correlation functions can be recorded with sufficiently low statistical uncertainty. However, in a real-world implementation, the observed correlations are affected by channel loss, accidental coincidences, imperfect interference, polarization mismatch, and other experimental misalignments, giving $C<1$. A  theoretical model incorporating such effects, and a derivation of the ideal expressions presented above, is provided in Supplementary Note \ref{sec: Model considering experimental imperfections}.

\subsection{Experimental Setup}

\begin{figure*}[t]
  \centering
  \includegraphics[width=\textwidth]{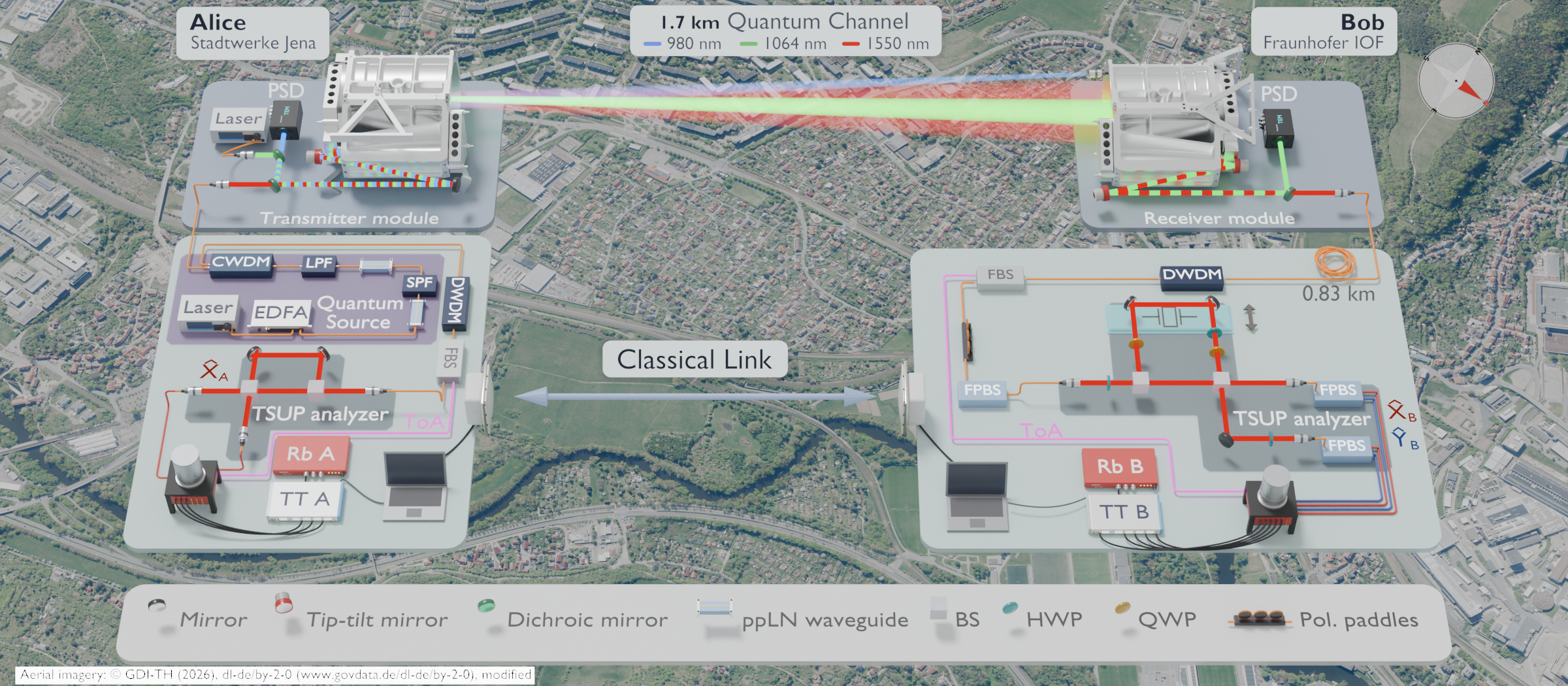}
  \caption{Illustration of the entanglement-based RFI-QKD experiment. BS: beam splitter. CWDM: coarse wavelength division multiplexer. DWDM: dense wavelength division multiplexer. EDFA: Erbium-doped fiber amplifier. FBS: fiber beam splitter. FPBS: fiber polarizing beam splitter. HWP: half-wave plate. LPF: long-pass filter.  ppLN: periodically poled Lithium Niobate. SPF: short-pass filter. PSD: position-sensitive detector. QWP: quarter-wave plate. Rb: rubidium clock. TOA: time of arrival basis. TSUP: time superposition basis. TT: time tagger.}
  \label{fig:setup}
\end{figure*}

The experimental setup on a deployed free-space link is shown in Fig.~\ref{fig:setup}. All experiments are performed with a fully fiber-based energy-time entangled photon-pair source (EPS) based on type-0 spontaneous parametric down conversion (SPDC). A continuous-wave laser at $1559.79\,$nm is initially frequency doubled via Second Harmonic Generation in a periodically poled lithium niobate waveguide, and subsequently used to generate entangled photon pairs via SPDC. The pairs are then separated and filtered by dense wavelength division multiplexers into 100\,GHz channels centered around $1556.55\,$nm (Bob) and $1563.05\,$nm (Alice). For more details, see "Source efficiency" in Methods.

At the analyzers, 50/50 fiber beam splitters (FBS) are employed to implement the random, passive basis choice between TOA and TSUP. In the TOA basis, photons are directed from the respective FBS output to the local single-photon detection system. 
Measurements in the TSUP basis are implemented using a modified Franson interferometer. On Alice's side, we use a commercial unbalanced Mach-Zehnder interferometer (UMZI) from Kylia, configured with a path-delay difference of $\tau_A=476$\,ps. 
On Bob's side, the interferometer is custom-assembled, consisting of a standard free-space UMZI with 50/50 beam splitters. Their variable delay detuning is controlled through a piezo-actuated translation stage, initially matched to that of Alice.
The input state of Bob's UMZI is set to diagonal polarization, which ensures a 50/50 splitting ratio between the two TSUP bases. The beam travels unmodified through the short arm, while it is transformed into circular polarization in the long arm, i.e.~imparting a phase shift of $\pi/2$ between horizontal and vertical polarization. After the interferometer, fiber polarizing beam splitters (FPBS) discriminate the four projections corresponding to  $X$- and $Y$-basis measurements (see Supplementary Notes \ref{sec:Modified interferometer} and \ref{sec: Model considering experimental imperfections} for more details). All output channels are connected to superconducting nanowire single photon detectors (SNSPD), and read out via time-tagging units each connected to a free-running rubidium clock.  

This design has two main advantages. First, the two polarization modes provide independent access to the $X$ and $Y$ MUBs. Second, because both polarization modes traverse the same interferometer, the relative phase is fixed, enabling the continuous orthogonality between $X_B$ and $Y_B$. 
A similar approach that maps time-bin encoding onto the polarization DOF has been recently demonstrated in \cite{giacomin:25}. In comparison, our method is more compact because it avoids transferring information between different DOFs, and utilizes the polarization DOF solely to multiplex the interferometer. Consequently, this eliminates potential polarization and thus temporal drifts between the transformation step and the projection measurement.

We then implement the scheme on a 1.7\,km intra-city free-space link in Jena, Germany \cite{goy:2021}. The sender (Alice) is located in a rooftop container at the Stadtwerke Jena utility company (STW), while the receiver (Bob) is located at Fraunhofer IOF. Both sides use 200\,mm aperture off-axis telescopes with a (de)magnification of 20x. 
The receiver is equipped with two fast-steering mirrors for correction of first-order aberrations, while the sender telescope is equipped with one tip-tilt mirror for compensation of medium-term drifts. 
Two beacon lasers at 1064\,nm (Alice to Bob) and 980\,nm (Bob to Alice) are employed, co- or counter-propagating with the quantum signal. After demagnification at each side, a dichroic mirror separates the two beams for quadrant detection. Additional spectral filters reduce solar noise and beacon leakage into the quantum channel. 
We estimate an atmospheric turbulence strength $C_n^2$ at 1550\,nm between $1.9\cdot 10^{-15}$ and $3.2\cdot 10^{-14}$ (Fried parameters of 2.9\,cm to 15\,cm) during the experiments, making active turbulence correction fundamental for efficient single-mode fiber coupling. Further details can be found in Supplementary Note \ref{sec:appendix_FSO}. We achieved $-12$\,dB average fiber-to-fiber transmission efficiency. Following single-mode fiber coupling, the quantum signal is sent to Bob's building and laboratory through an additional 0.84\,km-long fiber.

\subsection{Protocol implementation}
\label{sec:Results}

\begin{figure*}[ht]
    \centering
    \includegraphics[width=\linewidth]{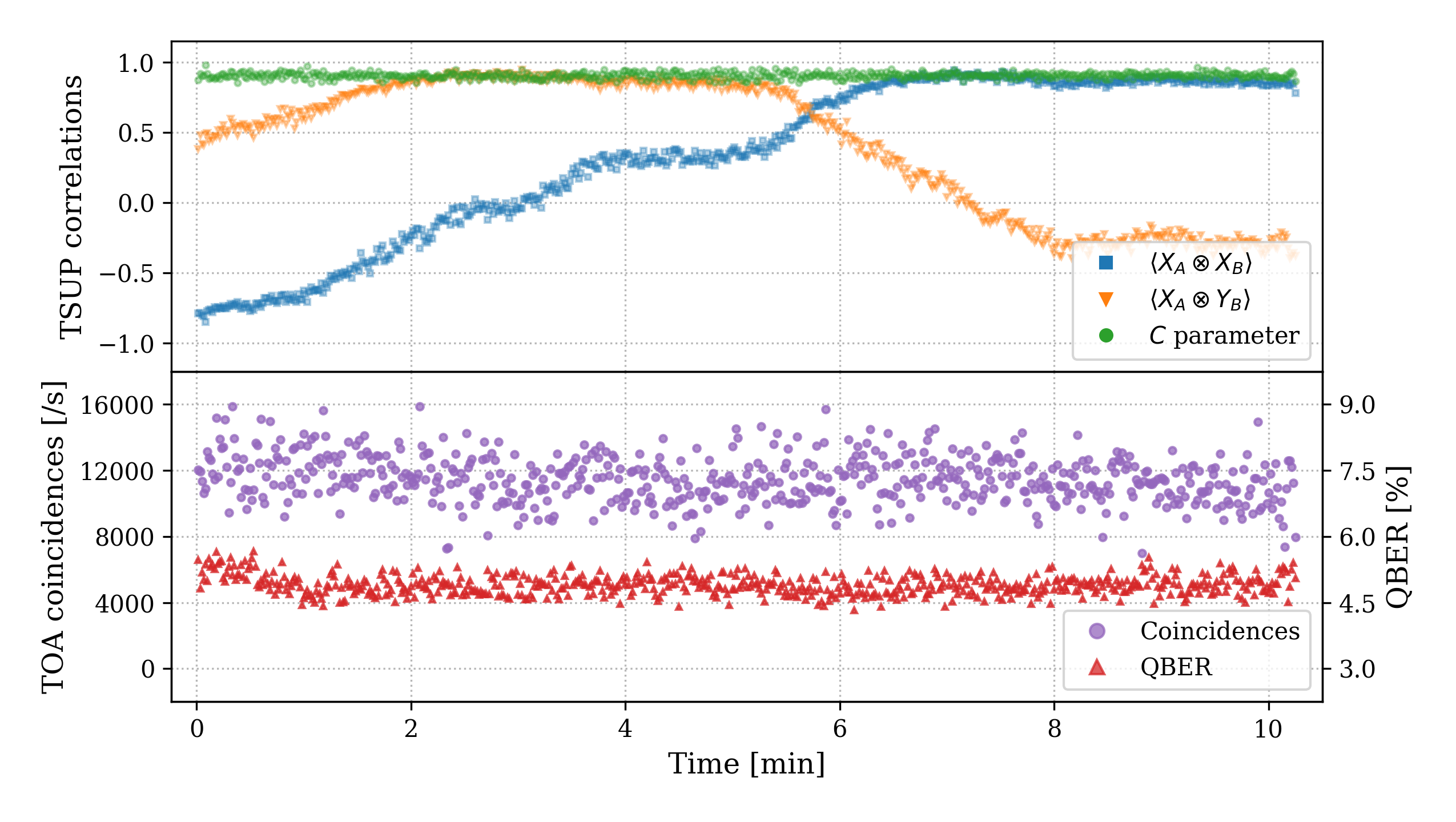}
    \caption{Measurement results of a 10-minute long run of the setup, showing the influence of natural drifts on the individual correlation strengths. Top: Correlations in time-superposition basis $\langle X_A \otimes X_B\rangle$ and $\langle X_A \otimes Y_B\rangle$ and $C$-parameter. The $C$-parameter stays at an average value of $C=0.905 \pm0.020$ (total range 0.97 to 0.85) over the entire time, while the individual correlation strengths vary due to mechanical and optical drifts of the analysis setups. Bottom: Coincidence counts in $\langle Z_A \otimes Z_B\rangle$ and QBER $Q_Z$, showing the stability of the $Z$-basis correlations and resulting error rate, with mean coincidence rates of $11.5\cdot10^3\,$pairs/s. All data points correspond to 1\,s of measurements.}
    \label{fig:0506}
\end{figure*}

\begin{figure*}
    \centering
    \includegraphics[width=\linewidth]{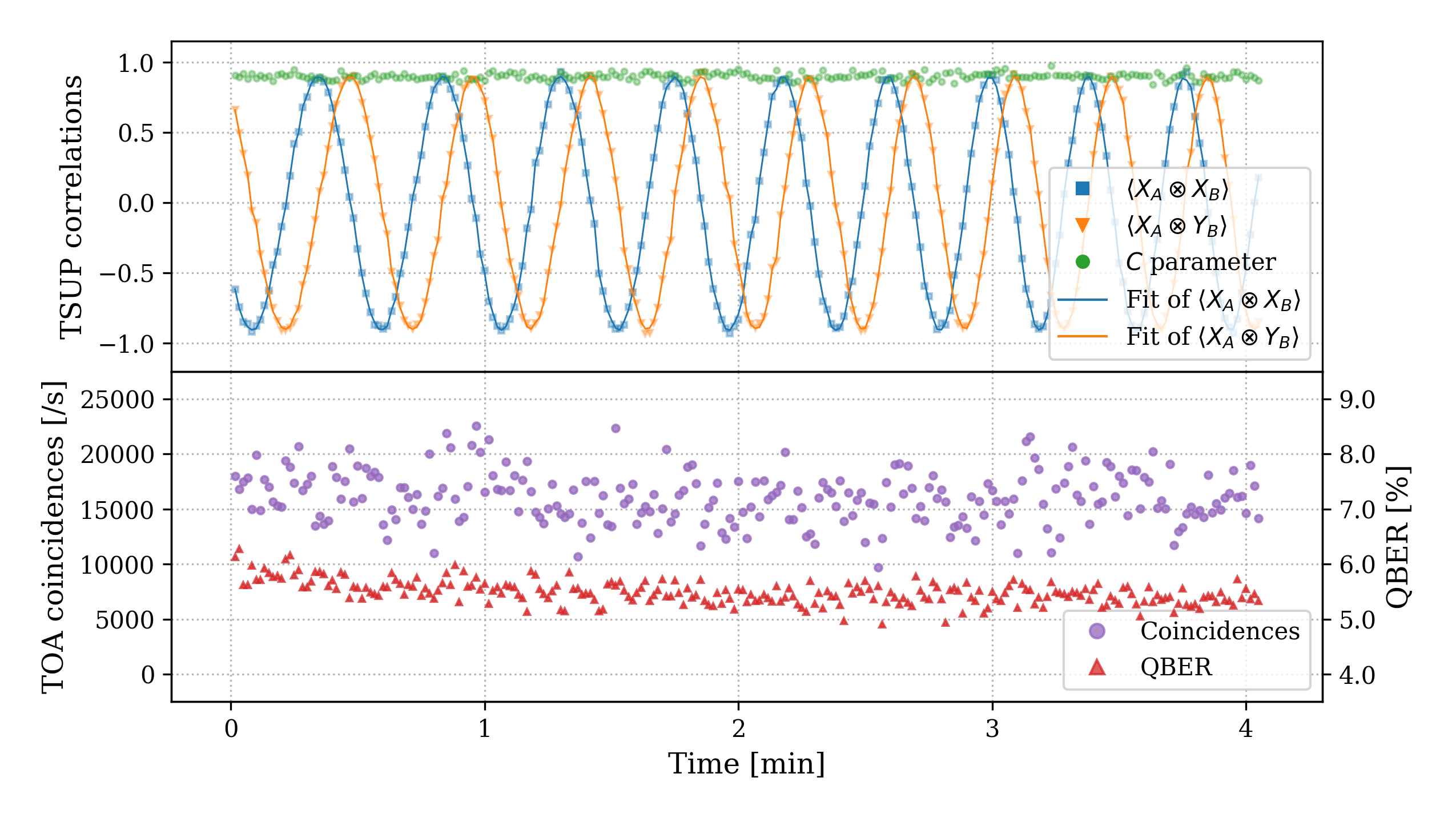}
    \caption{Measurement results of a 4-minute long scanning run of the setup, showing the influence of artificial drifts on the individual correlation strengths. Top: Correlations in time-superposition basis $\langle X_A \otimes X_B\rangle$ and $\langle X_A \otimes Y_B\rangle$ and $C$-parameter. The $C$-parameter stays constant despite relative phase drifts of up to 0.29\,rad/s between Alice and Bob. Bottom: Coincidence counts in $\langle Z_A \otimes Z_B\rangle$ and QBER $Q_Z$. All data points correspond to 1\,s of measurements.}
    \label{fig:0508}
\end{figure*}

We implemented the protocol on the free-space-to-fiber link in daylight, first without any deliberately introduced relative phase shifts between Alice and Bob (Fig.~\ref{fig:0506}) and later with an additional nonlinear drift (Fig.~\ref{fig:0508}). In both measurements, we calculate the correlators $\langle X_A \otimes X_B\rangle$, $\langle X_A \otimes Y_B\rangle$ and $\langle Z_A \otimes Z_B\rangle$, using a coincidence window of $ t_{w}=300$\,ps, and estimate QBER and asymptotic key rate. We visualize all parameters with $1\,$s integration blocks. Both measurements were corrected for residual non-orthogonality between $X_B$ and $Y_B$, as described in Methods section "Interferometer characterization". For description of the data processing pipeline and QBER calculation, see Methods section "Data processing".

Figure \ref{fig:0506} shows the performance of the protocol under natural thermal and mechanical fluctuations. The $C$ parameter stays constant and independent of the relative phase, with a mean value of $0.905\pm0.020$, despite relative phase drifts of 0.005\,rad/s (mean) up to 0.024\,rad/s (maximum) per 10\,s interval. For these values of $C$, the error threshold is roughly $17\%$, such that our QBER of $4.90\%$ is well inside the key-generating regime (see Supplementary Note \ref{sec: Security} for details). 
The coincidence rate in the $Z$-basis also remains stable, despite atmospheric fluctuations, due to the adaptive optics system at the receiver. We achieve an average TOA coincidence rate of $11.47\,$kHz.

In Fig.~\ref{fig:0508} we implement additional relative drift between Alice and Bob by detuning the UMZI delay $\tau$ via a linear translation of the long-arm mirrors. We apply a linear chirp, increasing from $0.20$\,rad/s to  $0.29$\,rad/s during the measurement. Regardless, $C$ stays stable and independent of $\phi_B$, with an average value of $C=0.900\pm0.022$. The measurement was taken two days after the measurement of Fig.~\ref{fig:0506}. The coincidence rate increases to $16.03\,$kHz and the QBER increases to $5.47\%$, largely due to a source brightness increase between the measurement days.

We then estimate asymptotic key rates, using an error correction efficiency factor of $f_{EC}=1.1$ (see "Key rate estimation" in Methods for details). For the measurement of Fig.~\ref{fig:0506}, we attain an average asymptotic key rate of $4.76\,$kbit/s (0.415\,bits per sifted coincidence) during the measurement, and $6.05\,$kbit/s (0.377\,bits/coincidence) in Fig.~\ref{fig:0508}. %
However, the simultaneous demands of fulfilling the slowly-varying assumption and minimizing finite size effects pose a challenge to RFI protocols \cite{SheridanLe:10}: block sizes need to be large enough to allow for nonzero finite-size secure key, while the relative phase drift per block should typically (maximally) stay below 0.5\,rad (1\,rad) to keep the reduction of $C$ to below 1\% (4\%), assuming linear drifts. Following \cite{SheridanLe:10}, we can indicatively estimate the finite size key rates under collective attacks. For the measurement of Fig.~\ref{fig:0506}, we find that block sizes of 60\,s result in 10 blocks with an average drift of 0.3\,rad per block. This results in an average secure key rate of $3.45\,$kbit/s, with all blocks giving positive finite-size secure key. For the measurement of Fig.~\ref{fig:0508}, the drift speeds prohibit block sizes beyond a few seconds, and the secure key rate drops to $0.13$\,kbit/s for block sizes of 4\,s.

\subsection{Feasibility analysis for Satellite-based Quantum Networks}
\label{sec:Satellites}

We now study the feasibility of temporal-entanglement-based RFI-QKD for single-downlink satellite scenarios.
We focus on the effect of Doppler shifts, as most other satellite-specific challenges are shared between all protocols (high losses, strong fluctuations, limited on-satellite detection capabilities), or negligible for our approach (satellite rotation, depolarization). We restrict our analysis to a satellite in an orbit comparable to the Micius mission (approximately 500\,km altitude), and for the most challenging scenario of a direct overpass, where relative velocity and acceleration between satellite and ground are maximized. This leads to a maximal relative velocity parameter $|\beta|=|v/c|=2.36\cdot10^{-5}$. We neglect the effects of the Earth's rotation and gravitational shifts.

Conveniently, the relativistic Doppler effect induces exactly the kind of shift that the protocol is designed to be robust against. The downlink photon is frequency-shifted to $\omega\approx(1-\beta)\omega_B$ in first order. This translates into a phase shift in the receiver UMZI of 
\[ \phi_B(\beta)=(\omega_B(1-\beta))\tau_B,
\] for a Doppler-dependent phase component of \cite{agnesi:25}
\begin{equation}
   \phi_D=-\beta\omega_B\tau_B. 
\end{equation}
This applies only to the TSUP basis, and equally to the $X$ and $Y$ measurements at Bob. For an UMZI imbalance of $\tau_B=476\,$ps, this results in phase shifts of $\Delta\phi_D\leq\pm13.6\,$rad over an entire overpass, and drift speeds of up to $\dot{\phi}_D\leq0.21\,$rad$/$s at the zenith. For more details on the model, see Supplementary Note \ref{sec:doppler_appendix}. 

In Fig.~\ref{fig:0508}, we already demonstrated drift speeds of up to 0.29\,rad/s, i.e.~more than the highest possible drift contribution from Doppler shifts at this altitude, without measurable impact on $C$ parameter and protocol performance with estimation windows of 1\,s. The applied phase excursion of 59\,rad is also more than double the maximum excursion during a Micius-like pass ($\leq28$\,rad).
However, RFI-QKD includes the assumption of a slowly varying reference frame angle during each estimation window. At very high losses, these windows could reach lengths of minutes, such that uncompensated drifts would reduce the value of $C$, and thus the SKR, eventually below the threshold of secure key generation. This would include both the phase drift from natural fluctuations as well as Doppler shifts.
A detailed analysis of drifts and phase walks in the 6-4-state protocol can be found in \cite{Tannous:25}. 

However, the estimation window can be extended by compensating the Doppler contribution through a detuning of $\tau_B$, e.g.~by piezo-actuated translation of the long-arm mirrors of the UMZI, analogous to the procedure used in Fig.~\ref{fig:0508}. 
The determination of the detuning to be applied at each point is straightforward from orbital parameters and tracking data. The compensation of the Doppler-induced phase shift during the direct overpass would require a total translation of \begin{equation}
    \Delta L =\frac{1}{2}(\beta_{max}-\beta_{min})\cdot c\,\tau_B\approx 3.4\,\mu m .
\end{equation}
This is fully feasible with current commercially available components, and requires no external stabilization signal. Alternatively or additionally, the "free-running" RFI-QKD scheme could be employed to achieve secure key rate under finite size constraints without active compensation, where events are sorted according to the estimated reference frame angle \cite{tang:22}. The latter has already been utilized in a recent prepare-and-measure RFI-QKD experiment on a hybrid link with transmission losses above 30\,dB \cite{fan:26}.

The key-generating time-of-arrival basis remains unaffected by relative velocity between sender and receiver, except for the continuous change in time of flight. This necessitates a dynamical adjustment of the timestamp synchronization, which can be straightforwardly implemented in post-processing from tracking data. If it is combined with correlation-based synchronization methods, it also eliminates the need for external synchronization sources \cite{spiess:23}. 

\section{Discussion}
\label{sec:Discussion}
This work demonstrates that RFI-QKD based on energy-time-entanglement is well suited to free-space and hybrid links. We implement a fully time-encoded entanglement-based 6-4 RFI-QKD on a deployed free-space-to-fiber link, without any phase reference or active phase stabilization. Operating in daylight, we achieve continuous generation of asymptotic key rates of 4.76\,kbit/s (0.415 bits/coincidence, QBER 4.90\%) under drift speeds that indicatively allow positive secure key rate under finite size constraints. We also show asymptotic key rates of up to $6.05$\,kbit/s (0.377 bit/coincidence), at an average QBER of 5.47\%, under artificially induced phase drifts.

Our analyzer design enables a fully passive state analysis, with the quantum information being entirely encoded in the time domain. "Fully passive" here does not refer the (active) beam correction at the free-space link transceivers, which is required for efficient transmission on long-distance atmospheric links, but to the lack of shared phase or time references between the TSUP analyzers.
In previous work, conversion from polarization to time \cite{Tannous:25} or time to polarization \cite{giacomin:25} was utilized. Instead, we leverage the polarization DOF only as an ancillary multiplexing resource rather than for information encoding. Specifically, we implement two interferometers along the same optical path using polarization multiplexing, thereby passively stabilizing the offset between Bob's $X$ and $Y$ basis. This approach is also compatible with fiber-based implementations, and especially suited to terrestrial links with strong fluctuations (e.g. suspended fibers), and/or space-constrained end nodes. We anticipate that the quadrature measurements presented here will be particularly valuable for processing time-encoded information in a wide range of interferometric experiments, from applications in quantum optics to classical communications and imaging. 

In the current configuration, polarization drifts would reduce the key rate due to the fiber-based polarization beam splitter in front of Bob's TSUP analyzer. However, coarse polarization correction based on minimizing the count rates in the empty port, or based on a polarization reference, would be sufficient for stable key generation, as the QBER is not increased from polarization drifts beyond the impact of a reduced SNR.
State-of-the-art SNSPDs also allow us to choose a UMZI delay of $\tau=476\,$ps, significantly shorter than in comparable entanglement-based experiments, further increasing our stability against thermal and frequency drifts. 

The asymptotic key rate and QBER are already better than or comparable to many reported experiments (see Supplementary Note \ref{sec:appendix_comparison}), and can be improved in various manners. Higher-order and high-frequency turbulence correction through deformable mirrors could reduce the transmission loss of the free-space link, specifically the single-mode fiber coupling efficiency. Depending on the transmission losses and drift speeds, the splitting ratio between TSUP and TOA basis might be adapted to increase the fraction of sifted key, or reduce the necessary integration window of the $C$ parameter, respectively \cite{cao:13}. The source brightness can be optimized to the specific losses and detection parameters \cite{neumann:21}. Daylight noise can be further reduced through narrow band-pass filters, which would reduce QBER and increase the fraction of key bits per coincidence; however, we emphasize that we are in the key-generating regime in daylight using only off-the-shelf bandpass and longpass filters, due to the strong spatial filtering from single-mode fiber coupling.

We believe our approach is particularly suited towards single-downlink satellite experiments. Alice's analyzer does not require any active element, stabilization or compensation scheme. 
Moreover, energy-time encoding is particularly robust to atmospheric downlink transmission effects \cite{jin:19}. As discussed in \ref{sec:Satellites}, Doppler drifts are not prohibitive, and can be compensated with off-the-shelf components and open-loop compensation systems, or tolerated in the free-running scheme. The main drawback of this scenario is the high single count rate at Alice's receiver, which would necessitate space-borne single photon detectors with low jitter and low dead time, an area of active research and development \cite{you:18}.
Lastly, our approach also opens the door to harnessing the inherent high-dimensionality of energy-time entanglement \cite{bulla:23, kanitschar:24}, offering the potential advantages of enhanced noise tolerance and increased information capacity \cite{sheridan:10,islam:17, ecker:19}.

\section{Methods}

\textbf{Source efficiency}
\label{sec:EPS}
\\
The source performance is first characterized at Alice’s site using the same filtering configuration as in the free-space-link experiment. 

Phase-matching of the ppLN waveguides is optimized for operation at 1560\,nm using temperature controllers with a stability of 0.01\,\degree C, operated at a setpoint of $\sim$40\,\degree C. Brightness was estimated at $7.02 \times 10^5 \text{ pairs/s/mW/nm}$ by considering the amount of pairs produced per milliwatt of pump power and spectral width of the DWDMs in nanometers. 
Similarly, these measurements corresponded to a measured heralding efficiency of approximately 24\%, without correcting for background noise, optical losses or detection efficiency. 
Notably, neither the source breadboard environment nor the interferometers were actively temperature stabilized.
\newline

\textbf{System efficiency}
\label{sec:methods_systemefficiency}
\\
Although individual contributions to the total system efficiencies were not monitored during the experiments, the total efficiency of the free-space link was characterized under comparable link conditions. The loss amounted to 12\,dB on average, including both telescopes, both tip-tilt correction systems, all auxiliary terminal optics, and the receiver's single-mode fiber coupling efficiency prior to photon transmission to Bob's laboratory.

Additional loss after fiber propagation amounts to $\sim1.5\,$dB, while fiber connections and fiber splitters contribute a further $\sim2\,$dB loss. The insertion loss for Alice's commercial interferometer and Bob's custom interferometer are $\sim2\,$dB and $\sim4\,$dB, respectively, and the fiber PBS incurs $\sim1\,$dB loss. Both SNSPD systems of Alice and Bob exhibit detection efficiencies of $90\,$\%, but differ in timing jitter. Alice's portable system (Quantum Opus) achieves $\sigma_{\text{det}_1}\sim90\,$ps FWHM, while the Bob's system (IDQ) provides $\sigma_{\text{det}_2}\sim40\,$ps FWHM. 
Finally, the timetaggers (QuTools) introduce an additional $\sigma_{TT_A}=16.5\,$ps and $\sigma_{TT_B}=23.55\,$ps jitter per channel in Alice and Bob respectively. Thus, the total detection jitter, without taking into account additional jitter due to time synchronization, amounts to $\sigma=\sqrt{\sigma_{\text{det}_1}^2+\sigma_{\text{det}_2}^2+\sigma_{TT_A}^2+\sigma_{TT_B}^2}\approx102\,$ps. 
\newline

\textbf{Interferometer characterization}\\
\label{sec:methods_interferometer}
In the TSUP basis, the security proof requires a relative angle of exactly 90\degree~between $X_B$ and $Y_B$. In any actual experimental setup, there will be an additional angle difference $\chi_B$, such that one actually measures the observable
\begin{equation}
    \langle X_A \otimes Y'_B \rangle = \cos\chi_B \,\langle X_A \otimes Y_B \rangle + \sin\chi_B \, \langle X_A \otimes X_B \rangle.
\end{equation}

When calculating the $C$ parameter from direct measurements according to Eq.~\eqref{eq:theory_C}, it would be overestimated for certain values of $\phi=\phi_A+\phi_B$, which an eavesdropper could exploit. The orthogonality assumption can be fulfilled through a Heydemann correction of the TSUP correlators \cite{heydemann:81}. For this, we plot the TSUP data in phase space with axes $\langle X_A \otimes X_B \rangle$ and $\langle X_A \otimes Y'_B \rangle$. The data form an ellipse centered on the origin, given by (see Supplementary Note \ref{sec: Model considering experimental imperfections} for details)

\begin{gather}
    \begin{aligned}
    \label{eq:heydemann_fit}
        \langle X_A \otimes X_B \rangle &= V_1 \cos\phi, \\
        \langle X_A \otimes Y'_B \rangle &= V_2 \sin(\phi + \chi_B).
    \end{aligned}
\end{gather}

\begin{figure}
    \centering
    \includegraphics[width=\linewidth]{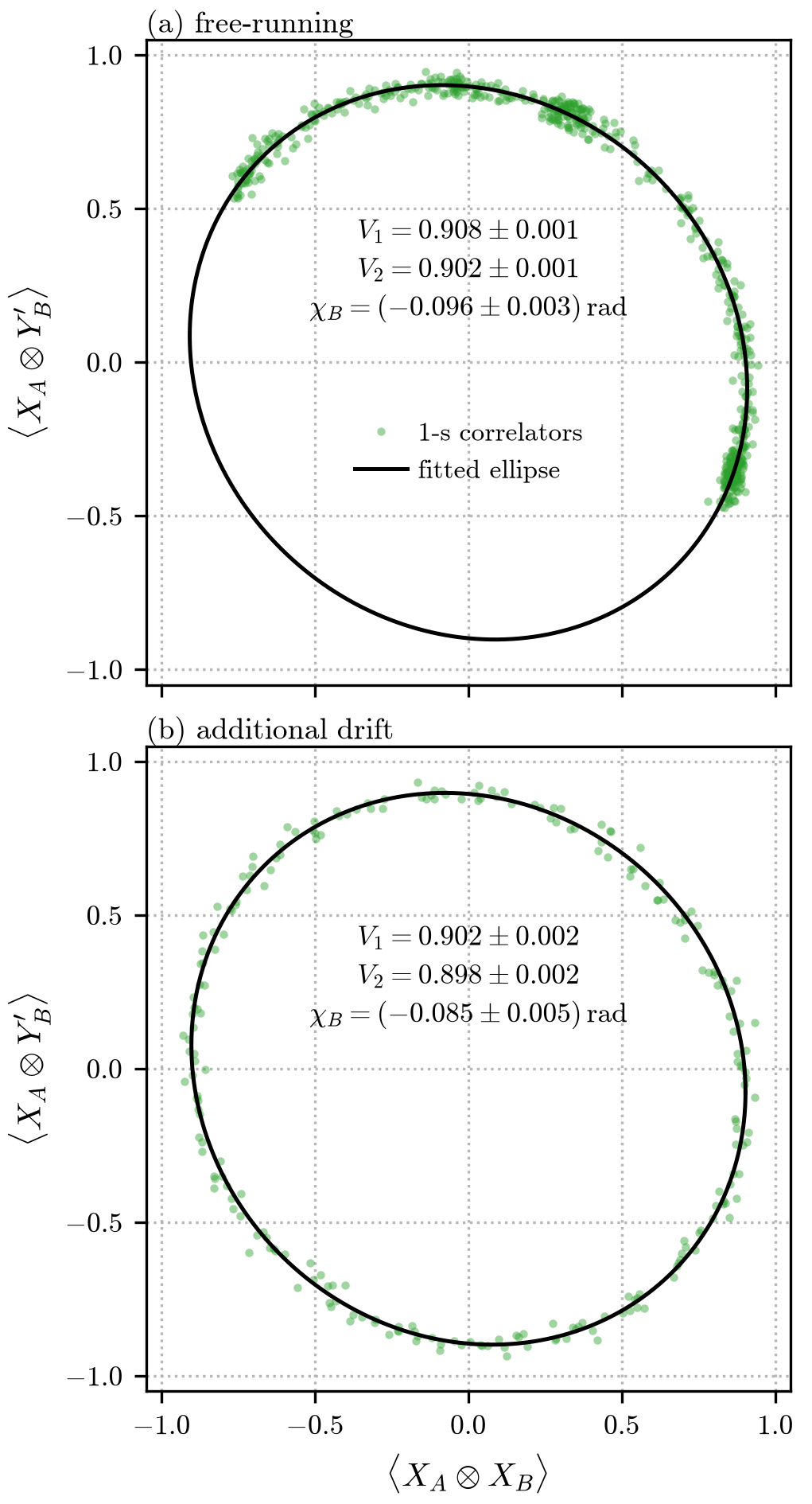}
    \caption{Phase space representation of measured TSUP correlators $\langle X_A \otimes X_B \rangle$ and $\langle X_A \otimes Y'_B \rangle$. (a): Data of Fig.~\ref{fig:0506}, with only natural thermo-mechanical and optical fluctuations. (b): Data of Fig.~\ref{fig:0508}, with additional drifts applied. The ellipses are given by a weighted least-squares fit of Eq.~(\ref{eq:heydemann_fit}).}
    \label{fig:ellipse}
\end{figure}

We can extract values for $V_1,V_2$ and $\chi_B$ from the best-fit parameters of the ellipse. The results are shown in Fig.~\ref{fig:ellipse}.
We find that the quadratures were initially misaligned by an angle $\chi_B=-0.096\pm0.003\,$rad in Fig.~\ref{fig:0506}, and $\chi_B=-0.085\pm0.005\,$rad in Fig.~\ref{fig:0508}, but stable during each day. Hence, we calibrate each run with its own data, while in future protocol implementations the calibration could be performed with a trusted reference, before collecting key data.
\newline

\textbf{Data processing}\\
\label{sec:methods_data}
The timetaggers are synchronized initially from an increase in single count rates upon pump startup, and all individual timestamps are further corrected for a linear clock drift of 255\,ps/s between Alice and Bob. In the TOA basis, this results in a single peak centered around $t_A-t_B=0$. We take the coincidence rates $N_0$ in the interval $\pm \tau_w/2$, and $N_{\tau}$ in the combined intervals $\pm\tau (\pm \tau_w/2)$. The latter two intervals are required because the $C$ parameter does not distinguish between time-correlated states and time-anticorrelated states with an arrival time difference of $\tau$. Instead, their presence has to be detected via the QBER, which is then calculated as
\begin{equation}
    Q_Z=\frac{N_{\tau}}{N_0+N_{\tau}}.
\end{equation} 

The Heydemann correction, using the extracted values of $\chi_B$ as described above, is implemented as
\begin{equation}
    \langle X_A \otimes Y_B \rangle = \frac{\langle X_A \otimes Y'_B \rangle - \sin\chi_B\,\langle X_A \otimes X_B \rangle}{\cos\chi_B}.
\end{equation}
The $C$ parameter is then calculated from the corrected TSUP data according to Eq.~\eqref{eq:theory_C}. The reduced visibilities of roughly 0.9 are a combination of accidental coincidences in the TSUP basis and experimental imperfections, such as polarization-dependent phase shifts in the interferometer.
\newline

\textbf{Key rate estimation}\\
\label{sec:methods_keyrate}
To estimate the asymptotic secure key rate $R_s$, we employ the Koashi-Preskill formula for two-basis protocols \cite{koashi:03,ma:07}, $R_s=N[ 1 - f_{EC} h_2(Q_\text{Z}) - h_2(Q_\text{C})]$. Here, N denotes the coincidence rate in the key-generating $Z$ basis, $Q_Z$ and $Q_C$ are the QBER in the $Z$ and the effective $C$ bases, respectively, and $h_2(x)=-x\log_2(x) - (1-x)\log_2(1-x)$ is the binary entropy function. We assume an error-correction efficiency of $f_{EC} = 1.1$ \cite{neumann:21,krzic:23}, although other works have considered even better efficiencies \cite{pelet:23}. The effective $C$ basis is constructed by combining the $X$- and $Y$-basis measurements of one user, thereby eliminating the dependence on phase drift. Its associated error rate is inferred from the visibility of the $C$-parameter according to $Q_C=\frac{1-C}{2}$.

We can indicatively estimate the finite key length under collective attacks, following \cite{scarani:08,SheridanLe:10}, as 
\begin{multline}
    \ell = n\left[1-h\!\left(\frac{1-C^L}{2}\right)-7\sqrt{\frac{\log_2(2/\overline{\varepsilon})}{n}}\right] - n\, f_{EC}\, h(Q_Z) \\
    - \log_2(2/\varepsilon_{EC}) - 2\log_2(1/\varepsilon_{PA}),
\end{multline}
with $n$ being the number of sifted coincidences in the $Z$ basis per block, $C^L$ the Clopper-Pearson bound on $C$ calculated from TSUP statistics \cite{clopper:34}, and $\varepsilon_{EC}=\varepsilon_{PA}=\varepsilon_{PE}=\overline{\varepsilon}=10^{-10}$ the epsilon parameters for error correction, privacy amplification, parameter estimation, and smoothing. A detailed security proof, also valid against coherent attacks and implementation-specific side channels, is outside the scope of this work.
\newline

\section*{Acknowledgements}
The authors thank %
Oskar Kohout, Christopher Spiess, and Mohamed Hassan for technical and methodological support on timing synchronization and postprocessing, and Markus Rothe for technical guidance and support with the operation of the free-space link. This work was supported by the joint program of the Natural Sciences and Engineering Research Council of Canada (NSERC) and the European Commission under Grant no. HyperSpace 101070168, and by the Federal Ministry of Research, Technology and Space (BMFTR) through the QuNET initiative. The presented results were partially acquired using facilities and devices funded by the Free State of Thuringia within the application center Quantum Engineering. M.L., M.V.S., C.S.G., M.C.P. and F.S. are part of the Max Planck School of Photonics supported by Dieter Schwarz Foundation, Max Planck Society, and Fraunhofer Society.

\section*{Author contributions}
M.L., M.V.S., N.T.V., K.J., C.S.G., C.A.M.L., M.C.P. and F.S. conceived the experiment. M.L., M.V.S., N.T.V., K.J. and M.C.P. developed the methodology. M.L., M.V.S., N.T.V., C.A.M.L., M.C.P. and F.S. provided the experimental resources. M.L., M.V.S. and N.T.V. performed the measurements. M.L., M.V.S., N.T.V., Y.H. and S.C. developed the software and curated the data. M.L., M.V.S., N.T.V., S.C. and K.J. analyzed the data and, together with M.C.P., validated the results. M.L., M.V.S., N.T.V., Y.H., S.C. and K.J. prepared the figures. M.L., K.B., C.A.M.L., M.C.P. and F.S. coordinated the project, and F.S. acquired the funding. M.L., N.T.V., S.C., K.J., K.B., C.A.M.L., M.C.P. and F.S. supervised the work. M.L., M.V.S., N.T.V., S.C., K.J., M.C.P. and F.S. wrote the manuscript, and all authors reviewed and edited it.

\section*{Data availability}
The data presented in the figures and that support the findings of this study are available from the corresponding authors on reasonable request.

\section*{Code availability}
The code used for data processing is available from the corresponding authors on reasonable request.

\bibliographystyle{apsrev4-2}
\bibliography{bibliography.bib}      

\appendix

\section{Security analysis}\label{sec: Security}
The security analysis follows the standard information-theoretic framework developed for reference-frame-independent quantum key distribution (RFI-QKD) \cite{Laing:2010}, adapted here to the case of energy-time entanglement. Alice and Bob ideally share a two-photon state entangled in energy-time, $\rho_{AB}=|\psi_{AB}\rangle\langle\psi_{AB}|$. Although the emitted state occupies an infinite-dimensional energy-time Hilbert space, the Franson interferometers project the detected photon pairs onto the two-dimensional subspace defined by the interfering early and late temporal modes. Consequently, the effective state relevant for security analysis can be treated within the standard two-qubit RFI framework. %
Next, we consider that the eavesdropper (Eve) has a purification of the final state $\rho^{'}_{AB}$ shared between Alice and Bob, which can be assumed as Bell-diagonal, $\rho^{'}_{AB}=\lambda_1|\Phi^{+}\rangle\langle\Phi^{+}|+\lambda_2|\Phi^{-}\rangle\langle\Phi^{-}|+\lambda_3|\Psi^{+}\rangle\langle\Psi^{+}|+\lambda_4|\Psi^{-}\rangle\langle\Psi^{-}|$.
such that $\sum_{i=1}^{4}\lambda_i=1$. All four Bell states are defined in a $2\times2$ Hilbert space, obtained by discretizing the original continuous (infinite) space. 
\begin{equation}
\begin{split}
  &|\Phi^{\pm}\rangle= \frac{|t\rangle|t\rangle\pm|t+\tau\rangle|t+\tau\rangle}{\sqrt{2}},\\
  &|\Psi^{\pm}\rangle= \frac{|t\rangle|t+\tau\rangle\pm|t+\tau\rangle|t\rangle}{\sqrt{2}} 
\end{split}
\end{equation}
The key bits are generated from measurements in the time-of-arrival ($Z$) basis. The corresponding quantum bit error rate ($Q_Z$) for the state $\rho^{'}_{AB}$ is determined by, 
\begin{equation}
\label{eq:qber_theory}
   Q_Z=\frac{1-\langle Z_A\otimes Z_B\rangle}{2}=\lambda_3+\lambda_4 
\end{equation}
Similarly, the $C$ parameter defined in Eq. \ref{eq:theory_C} for the state $\rho^{'}_{AB}$ can be expressed in terms of $\lambda_i$ as, 
\begin{equation}
\label{eq:C_theory}
    C=\sqrt{\lambda_{1,2}^2+\lambda_{3,4}^2+2\lambda_{1,2}\lambda_{3,4}\cos(2\phi_A)}
\end{equation}
where $\lambda_{1,2}=\lambda_1-\lambda_2$, $\lambda_{3,4}=\lambda_3-\lambda_4$. $\phi_A$ represents the relative phase accumulated in Alice's interferometer due to slow environmental fluctuations. The explicit dependence on $\phi_A$ in Eq.~\eqref{eq:C_theory} arises from the theoretical description in which the interferometric phases of Alice and Bob are treated independently. Nevertheless, numerical optimization shows that the resulting threshold QBER and asymptotic secret-key rate are identical to those obtained from the phase-independent expression $C=\lambda_{1,2}+\lambda_{3,4}$ \cite{Tannous:25}. %

The experimentally measured quantities, $Q_Z$ and $C$ constrain the Bell-state probabilities ($\lambda_i$), thereby limiting the maximum information that an eavesdropper (Eve) can obtain. The asymptotic secret key rate is evaluated using the Devetak–Winter bound \cite{devetak:05},
\begin{equation}
r_s \geq 1 - h(Q_Z) - \max_{\{\lambda_i|Q_Z,C\}} I_E(Q_Z,C),
\end{equation}
where $I_E$ denotes Eve's accessible information quantified by the Holevo bound. For the Bell-diagonal state considered here, $I_E=H(\lambda_i)-h(Q_Z)$, yielding
\begin{equation}
\label{eq:skr_theory}
r_s = 1  - \max_{\{\lambda_i|Q_Z,C\}} H(\lambda_i)
\end{equation}
Here, $H(\lambda_i)=-\sum_{i=1}^{4}\lambda_i~\log_2(\lambda_i)$ is the Shannon entropy of the Bell-state probability distribution and $h(x)$ is the binary entropy.

\begin{figure}[ht]
    \centering
    \includegraphics[width=\linewidth]{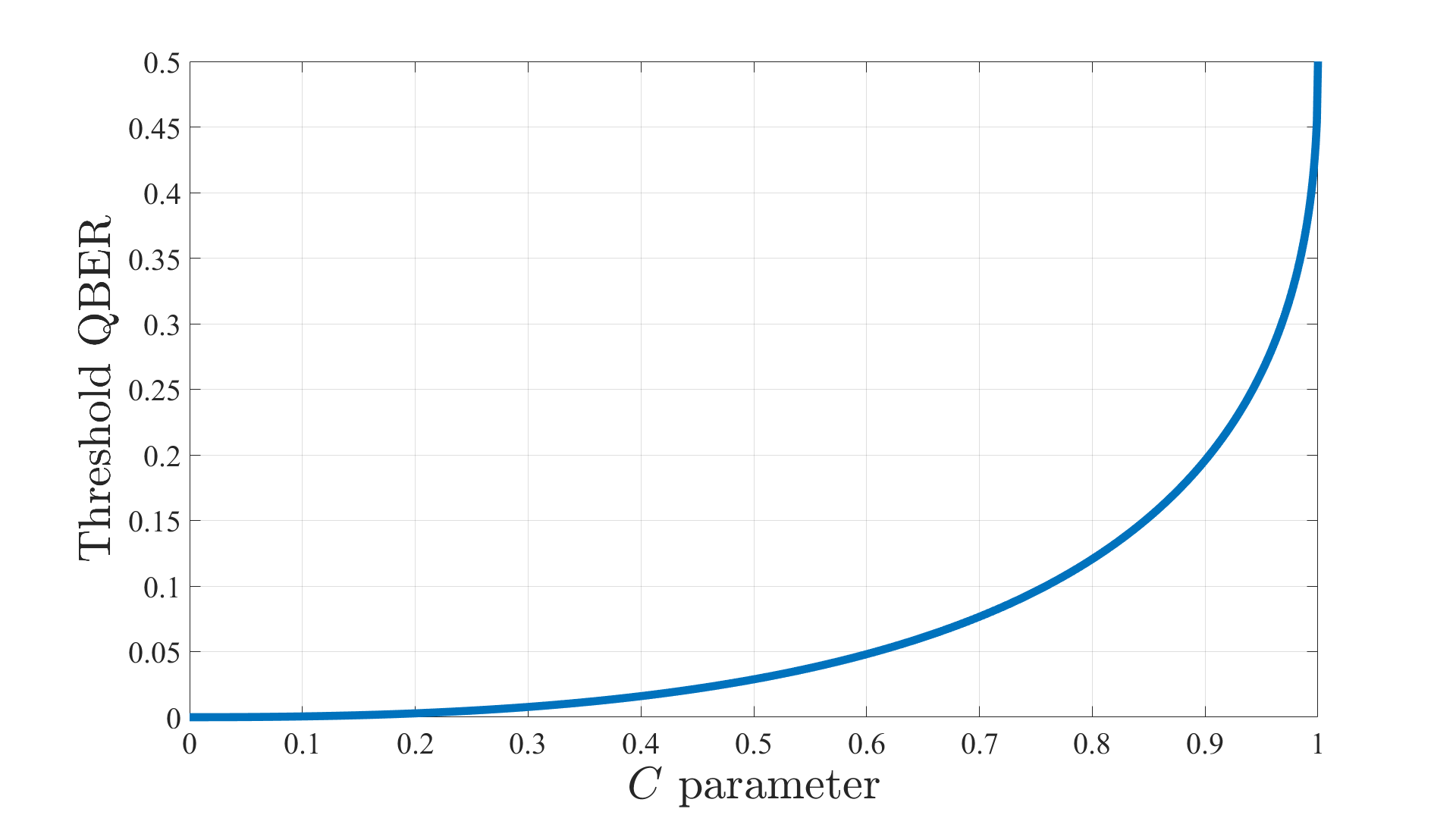}
    \caption{Maximum tolerable quantum bit error rate in $Z$-basis ($Q_Z$) for secure key generation as a function of the RFI correlation parameter $C$, calculated using Eq.~(\ref{eq:skr_theory}).}
    \label{fig:theory}
\end{figure}

Figure \ref{fig:theory} shows the threshold quantum bit error rate (QBER) as a function of the RFI correlation parameter $C$. The threshold QBER corresponds to the maximum value of $Q_Z$ for which a positive asymptotic secret key rate ($r_s>0$) can still be achieved for a given value of $C$. The threshold values are obtained numerically by jointly solving Eqs. (\ref{eq:qber_theory})–(\ref{eq:skr_theory}) under the Bell-state probability constraints.

\section{Modified interferometer for simultaneous $X$ and $Y$ measurements} %
\label{sec:Modified interferometer}

\begin{figure}[ht]
    \centering
    \includegraphics[width=\linewidth]{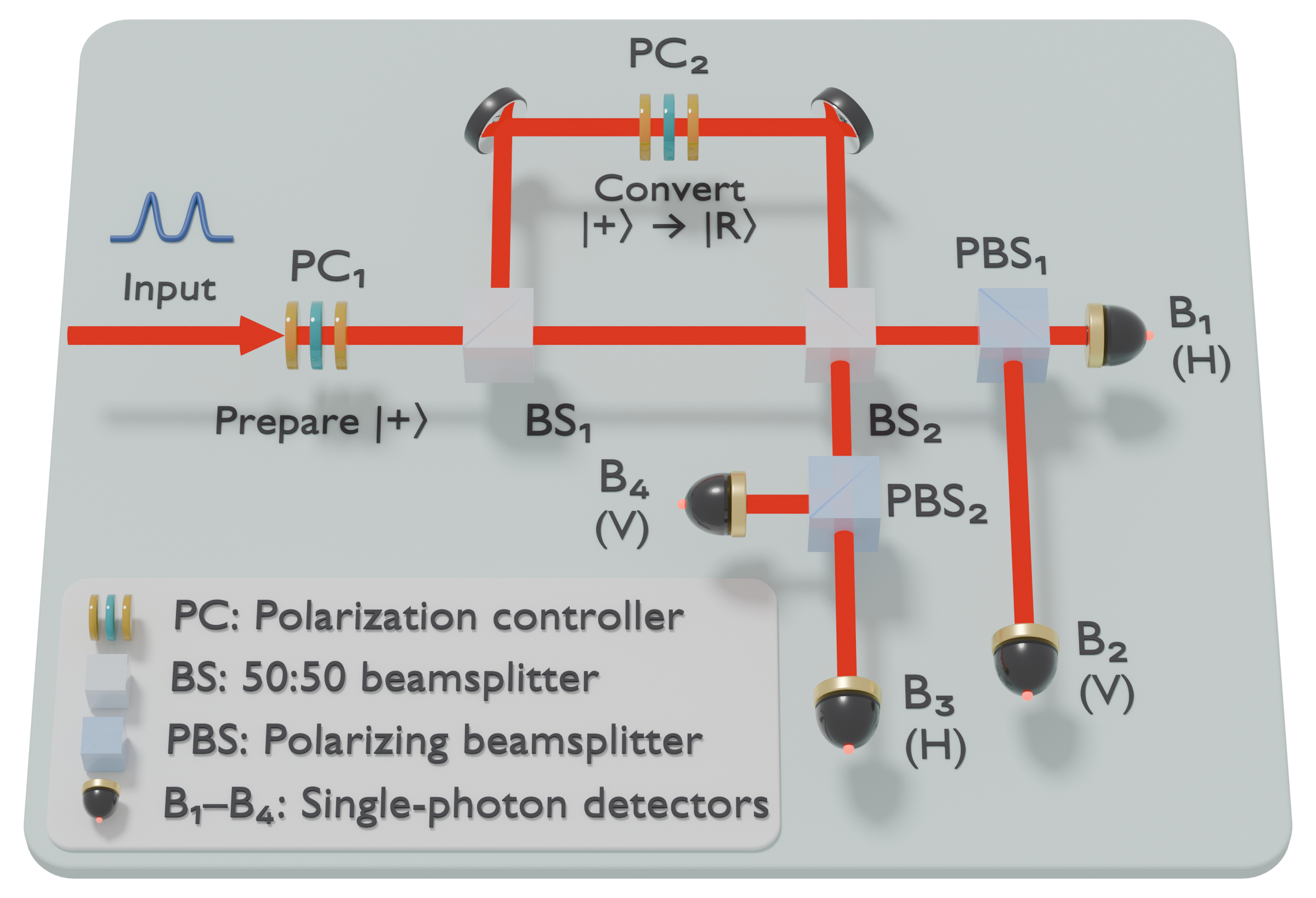}
    \caption{Schematic of the passive analyzer used in Bob's measurement setup, enabling simultaneous projective measurements in the complementary $X$ and $Y$ time bases. In the experimental realization, PC1 is instead implemented via a fiber polarizing beam splitter and one half-wave plate, which stabilizes the polarization state at a possible cost of reduced count rates.}
    \label{fig:Passive_analyzer}
\end{figure}

In this Supplementary Note, we describe the operation of the passive analyzer used in Bob's measurement setup. The analyzer shown in Fig. \ref{fig:Passive_analyzer} simultaneously implements projective measurements in the complementary $X$ and $Y$ time bases using a single UMZI and polarization multiplexing. To achieve this, two polarization controllers (PCs) manipulate the photon polarization states. At the UMZI input, PC1 prepares each incoming photon in the diagonal state, $|+\rangle=\frac{|H\rangle+|V\rangle}{\sqrt2}$, where $|H\rangle$ and $|V\rangle$ denote horizontal and vertical linear polarization, respectively. In the long arm of the MZI, PC2 functions as a phase retarder. It introduces a relative $\pi/2$ phase delay between the $|H\rangle$ and $|V\rangle$ components, thereby transforming the input state $|+\rangle$ to the right-circular polarization state, $|R\rangle=\frac{|H\rangle+i|V\rangle}{\sqrt2}$.

Let $\hat a_+^\dagger(t)$ denote the creation operator of a photon arriving at time $t$ in the diagonal polarization. The unitary transformation that is applied by a symmetric beam splitter follows $\hat a^\dagger\rightarrow\frac{\hat c^\dagger+i\hat d^\dagger}{\sqrt2}$ and $\hat b^\dagger\rightarrow\frac{i\hat c^\dagger+\hat d^\dagger}{\sqrt2}$, where $\hat a,\hat b$ denote the two input modes, and $\hat c, \hat d$ the two output modes. 
After the first beamsplitter, the photon propagates through the short and long arms of the interferometer with equal probability amplitudes. The short arm preserves the polarization, whereas the long arm delays the photon by $\tau$ and rotates its polarization from $|+\rangle$ to $|R\rangle$, i.e., $\hat d_+^\dagger(t)\rightarrow \hat d_R^\dagger(t+\tau)$. Consequently,
\begin{equation}
\hat a_+^\dagger(t)\rightarrow\frac{1}{\sqrt2}\left[\hat c_+^\dagger(t)+i\hat d_R^\dagger(t+\tau)\right].
\label{eq:BS1}
\end{equation}
With no additional relative phase between the MZI arms, and after the transformation applied by the second beam splitter, we find %
\begin{equation}
\label{eq:FinalOperator} 
\begin{split}
& \hat a_+^\dagger(t)\rightarrow\frac{1}{2}\left[\hat e_+^\dagger(t) - \hat e_R^\dagger(t+\tau) + i\hat f_+^\dagger (t) + i\hat f_R^\dagger (t+\tau)\right],
\end{split}
\end{equation}
where $\hat e, \hat f$ denote the two output ports of the interferometer. 
Afterwards, polarizing beamsplitters at each output of the MZI separate the horizontal and vertical polarization components into four output ports, labelled $B_1$, $B_2$, $B_3$, and $B_4$. Collecting all contributions, the complete operator transformation becomes
\begin{equation}
\label{eq:FinalOperator} 
\begin{split}
&\hat a_+^\dagger(t)
\rightarrow
\frac{1}{2\sqrt2}\Big[
\Big( \hat a_{B_1}^\dagger(t)-\hat a_{B_1}^\dagger(t+\tau) \Big) 
\\ &+ \Big( \hat a_{B_2}^\dagger(t) -i\hat a_{B_2}^\dagger(t+\tau) \Big)
+i\Big(\hat a_{B_3}^\dagger(t) + \hat a_{B_3}^\dagger(t+\tau) \Big)
\\ &
+i \Big(\hat a_{B_4}^\dagger(t) +i \hat a_{B_4}^\dagger(t+\tau) \Big) \Big].
\end{split}
\end{equation}
The detection probabilities at these ports 
depend on the temporal state of the input photon.
To describe this temporal degree of freedom, we define the $X$ and $Y$ bases, respectively, as
\begin{equation}
|t_\pm\rangle
=
\frac{|t\rangle\pm|t+\tau\rangle}{\sqrt2},
\qquad
|t_{r(l)}\rangle
=
\frac{|t\rangle\pm i|t+\tau\rangle}{\sqrt2}
\end{equation}
Applying the operator transformation in Eq.~\eqref{eq:FinalOperator} to either $X$-basis or $Y$-basis states produces three temporal modes at $t$, $t+\tau$ and $t+2\tau$. Only the events within the central time bin $t+\tau$ correspond to indistinguishable contributions from both interferometer arms, 
and therefore exhibit quantum interference. The early and late time bins arise from single-path events and are discarded. %

The passive analyzer therefore performs projective measurements in the complementary $X$ and $Y$ time bases simultaneously using a single interferometer. Since both measurement bases share the same optical interferometer, they experience identical optical path fluctuations and environmental perturbations, eliminating the need for phase stabilization between separate interferometers.

\section{Model considering experimental imperfections}
\label{sec: Model considering experimental imperfections}
The simplified visibility model presented in the main text captures the essential phase-dependent behavior of the measured correlations. In practice, however, several experimental imperfections, including channel loss, detector noise, imperfect interference, polarization mismatch, and asymmetric optical components, modify the measured coincidence statistics. In this Supplementary Note, we develop a more complete theoretical framework that explicitly incorporates these effects. Starting from the continuous energy-time entangled state produced by spontaneous parametric down-conversion, we derive the joint detection probabilities and obtain analytical expressions for the measured visibilities. The simplified model used in the main text is recovered as a special limiting case.

The initial state created from the source is considered as $|\Psi\rangle_{AB}=\int f(t_i,t_j) |t_i\rangle_A|t_j\rangle_B dt_idt_j$, such that $\int|f(t_i,t_j)|^2dt_idt_j=1$. %
We do not impose any particular analytical functional form on $f$. However, we assume the signal and idler photon arrival times are strongly correlated, as expected for SPDC, with a finite intrinsic correlation time.

We define $T$ as the photon accumulation time for each dataset. Over this interval, the slow-varying phase ($\phi$) of the Franson interferometer (FI) can be assumed to be constant, while still allowing sufficient statistics to be collected. During the acquisition time $T$, the source emits, on average, $N$ photon pairs. After transmission through the lossy channel, the number of genuine photon pairs, prior to temporal post-selection, is
\begin{equation}
    N_t=N\eta_A\eta_B
\end{equation}
where $\eta_{A(B)}$ denote the channel transmission efficiency in Alice's (Bob's) channel. In addition, accidental coincidences arise from uncorrelated single photons due to loss and noise in the transmission channels. Assuming Poissonian time statistics, which is justified since the coincidence detection window spans multiple temporal modes, their average number can be approximated as 
\begin{equation}
    N_a=\{N\eta_A(1-\eta_B)+I_A\}\{N\eta_B(1-\eta_A)+I_B\}\times \tau_w/T
\end{equation}
Here $I_{A(B)}$ represents the detected noise counts in Alice's (Bob's) arm, and $\tau_w$ is the coincidence window. We further introduce a distinguishability parameter $\nu$ ($0\leq \nu\leq 1$) to account for imperfections in the alignment of the FI, such as temporal mismatch between the two delayed arms or spatial mode mismatch between the two interferometer paths of each MZI. We model this by assuming that, among all true coincidences, $N_t\nu$ photon pairs are in the perfectly coherent state $|\Psi\rangle_{AB}$, while the remaining $N_t(1-\nu)$ pairs are in a classically correlated mixed state.

We now calculate the joint probability distributions $\{P_{XX}(i,j)\}$ and $\{P_{XY}(i,j)\}$ for three cases: a) an ideal, fully coherent two-photon state, b) a classically correlated mixed state due to source imperfection and distinguishability, and c) a mixed state from accidental coincidence events. 

In an unbalanced MZI, a photon can take four possible paths, corresponding to transmission or reflection at each of the two beamsplitters. We therefore assign four probability amplitudes, $\{a_i\}$ and $\{b_i\}$ for $i\in\{1,2,3,4\}$, to the possible paths in Alice's and Bob's interferometers, respectively, with $\sum a_i^2=1$, $\sum b_i^2=1$. To obtain the experimentally observable coincidence probabilities, we first model the transformation of single photons through the FI. On Alice's side, each photon state $|t_i\rangle_A$ is transformed as:
\begin{equation}
\label{eq:ExpImp1}
\begin{split}
    |t_i\rangle_A &\rightarrow |\tilde{t}_i\rangle_A=a_1|t_i\rangle_{A_1}-a_2e^{i\phi_A}|t_i+\tau\rangle_{A_1}+ia_3|t_i\rangle_{A_2}\\
    &+ia_4e^{i\phi_A}|t_i+\tau\rangle_{A_2}
\end{split}
\end{equation}
Here, $A_1$ and $~A_2$ denote the two detector outputs of Alice's MZI. On Bob's side, the first polarization controller (PC) prepares the polarization state $|\psi_\text{pol}\rangle$ of an incoming time-bin state $\left|t_j\right\rangle_B$. Since the polarization transformation is not time-dependent, the transformation factorizes, yielding $|\psi_\text{pol}\rangle\otimes|t_j\rangle_B$. In the upper arm of Bob's interferometer, the polarization is transformed to $|\psi_\text{pol}^{'}\rangle$. For the sake of generality, we consider arbitrary normalized polarization states, $|\psi_\text{pol}\rangle=\alpha|H\rangle+\beta|V\rangle$ and $|\psi_\text{pol}^{'}\rangle=\alpha^{'}|H\rangle+\beta^{'}|V\rangle$, with $|\alpha|^2+|\beta|^2=1$, $|\alpha^{'}|^2+|\beta^{'}|^2=1$, respectively. At each output port of Bob's MZI, a polarizing beam splitter separates the two orthogonal polarization components. We send the horizontally polarized outputs ($|H\rangle$)
to the detectors labeled $B_1$ and $B_3$, and the vertically polarized outputs ($|V\rangle$) to $B_2$ and $B_4$, for the first and second MZI output ports, respectively. Accordingly, the state $|t_j\rangle_B$ is transformed to:
\begin{equation}
\label{eq:ExpImp2}
\begin{split}
    |t_j\rangle_B\rightarrow& |\tilde{t}_j\rangle_B=b_1\alpha|t_j\rangle_{B_1}+b_1\beta|t_j\rangle_{B_2}+ib_3\alpha|t_j\rangle_{B_3}\\
    &+ib_3\beta|t_j\rangle_{B_4}+ib_4\alpha^{'} e^{i\phi_B}|t_{j}+\tau\rangle_{B_3}\\
&+ib_4\beta^{'} e^{i\phi_B}|t_{j}+\tau\rangle_{B_4}-b_2\alpha^{'} e^{i\phi_B}|t_{j}+\tau\rangle_{B_1}\\
&-b_2\beta^{'} e^{i\phi_B}|t_{j}+\tau\rangle_{B_2}
\end{split}
\end{equation}
After transmission through the FI, the initial state transforms as $|\Psi\rangle_{AB}\rightarrow\int f(t_i,t_j) |\tilde{t}_i\rangle_A|\tilde{t}_j\rangle_B dt_idt_j$. Using Eqs.~\eqref{eq:ExpImp1},\eqref{eq:ExpImp2} we can then construct the corresponding joint probabilities,
\begin{equation}
\label{eq:jointprobXX}
\begin{split}
&P_{XX}(+1,+1)=a_1^2b_1^2|\alpha|^2+a_2^2b_2^2|\alpha^{'}|^2+\gamma^{'} a_1b_1a_2b_2\cos(\phi^{'})\\
&P_{XX}(+1,-1)=a_1^2b_3^2|\alpha|^2+a_2^2b_4^2|\alpha^{'}|^2-\gamma^{'} a_1b_3a_2b_4\cos(\phi^{'})\\
&P_{XX}(-1,+1)=a_3^2b_1^2|\alpha|^2+a_4^2b_2^2|\alpha^{'}|^2-\gamma^{'} a_3b_1a_4b_2\cos(\phi^{'})\\
&P_{XX}(-1,-1)=a_3^2b_3^2|\alpha|^2+a_4^2b_4^2|\alpha^{'}|^2+\gamma^{'} a_3b_3a_4b_4\cos(\phi^{'})\\
\end{split}
\end{equation}

\begin{equation}
\label{eq:jointprobXY}
\begin{split}
&P_{XY}(+1,+1)=a_1^2b_3^2|\beta|^2+a_2^2b_4^2|\beta^{'}|^2-\gamma^{''} a_1b_3a_2b_4\cos(\phi^{''})\\
&P_{XY}(+1,-1)=a_1^2b_1^2|\beta|^2+a_2^2b_2^2|\beta^{'}|^2+\gamma^{''}  a_1b_1a_2b_2\cos(\phi^{''})\\
&P_{XY}(-1,+1)=a_3^2b_3^2|\beta|^2+a_4^2b_4^2|\beta^{'}|^2+\gamma^{''}  a_3b_3a_4b_4\cos(\phi^{''})\\
&P_{XY}(-1,-1)=a_3^2b_1^2|\beta|^2+a_4^2b_2^2|\beta^{'}|^2-\gamma^{''}  a_3b_1a_4b_2\cos(\phi^{''})\\
\end{split}
\end{equation}
where $\phi^{'}$ and $\phi^{''}$ denote the total accumulated phase in the FI, and $\phi^{'}=\phi_A+\phi_B+\arg(\alpha^*\alpha^{'})$, $\phi^{''}=\phi_A+\phi_B+\arg(\beta^*\beta^{'})$.\\

In Eqs.~\eqref{eq:jointprobXX} and \eqref{eq:jointprobXY}, detections at Alice's output $A_1~(A_2)$ correspond to the $X-$basis eigenvalues $+1~(-1)$, respectively. Similarly, in Bob's setup, detections at $B_1~(B_3)$ correspond to the $X-$basis eigenvalues $+1~(-1)$, while detections at $B_4(B_2)$ correspond to the $Y-$basis eigenvalues $+1~(-1)$, respectively. To obtain the joint probabilities, we first calculate the coincidence detection probability $p_{AB}^{i,j}(t_k,t_k+\delta)$, between any time $t_k$ and $t_k+\delta$, and then integrate over all $\delta$ values within a defined coincidence window $\tau_w$. %
Hence, we define:
\begin{equation}
P_{AB}(i,j)=\frac{1}{\Gamma}\int_{-\tau_w/2}^{\tau_w/2} p_{AB}^{i,j}(t_k,t_k+\delta)~d\delta
\end{equation}
where $\Gamma$ is a normalization factor. We also assume that the normalization condition 
\begin{equation}
\begin{split}
    &\int_{-\tau_w/2}^{\tau_w/2}|f(t_k,t_k+\delta)|^2d\delta\\
    &=\int_{-\tau_w/2}^{\tau_w/2}|f(t_k-\tau,t_k-\tau+\delta)|^2d\delta
    =\Gamma
\end{split}
\end{equation} 
holds, for all $t_k$. Furthermore, we define $\gamma^{'}=2\gamma|\alpha||\alpha^{'}|$ and $\gamma^{''}=2\gamma|\beta||\beta^{'}|$, where $0\leq \gamma\leq 1$ is defined as the overlap integral,
\begin{equation}
   \gamma=\frac{1}{\Gamma}\int_{-\tau_w/2}^{\tau_w/2}|f(t_k,t_k+\delta)f(t_k-\tau,t_k-\tau+\delta)|d\delta
\end{equation}

For a classically correlated mixed input state, the joint probabilities do not contain any interference terms. Hence, the last terms in  Eqs.~\eqref{eq:jointprobXX} and \eqref{eq:jointprobXY} vanish. We therefore denote the joint probability for these cases as $P_{AB}^{'}(i,j)=P_{AB}(i,j)-\{\text{interference term}\}$. For accidental coincidences, we can write the joint probabilities as $P_{AB}^{''}(i,j)=P_{A}(i)\otimes P_{B}(j)$. On Alice's side $P_{X}(+1)=a_1^2+a_2^2$, $P_{X}(-1)=a_3^2+a_4^2$, and on Bob's side $P_{X}(+1)=b_1^2|\alpha|^2+b_2^2|\alpha^{'}|^2$, $P_{X}(-1)=b_3^2|\alpha|^2+b_4^2|\alpha^{'}|^2$, $P_{Y}(+1)=b_3^2|\beta|^2+b_4^2|\beta^{'}|^2$, $P_{Y}(-1)=b_1^2|\beta|^2+b_2^2|\beta^{'}|^2$. \\

In the experiment, however, we typically measure total coincidence counts accumulated over a time interval $T$ for different measurement settings, rather than the joint probabilities directly. The expectation values $\langle XX\rangle$ and $\langle XY\rangle$, or equivalently the visibilities $V_{XX}$ and $V_{XY}$, are then defined as follows:
\begin{equation}
\label{eq:visibility}
\begin{split}
    V_{AB}=&\langle AB\rangle
    =\frac{\sum_{i=j}C_{AB}(i,j)-\sum_{i\neq j}C_{AB}(i,j)}{\sum_{i=j}C_{AB}(i,j)+\sum_{i\neq j}C_{AB}(i,j)}\\
    &i\in \{+1,-1\},~~j\in \{+1,-1\}
\end{split}
\end{equation}
The coincidence counts $C_{AB}(i,j)$ in Eq.~\eqref{eq:visibility} can be expressed in terms of the joint probabilities as 
\begin{equation}
    C_{AB}(i,j)=N_t\nu P_{AB}(i,j)+N_t(1-\nu)P_{AB}^{'}(i,j)+N_aP_{AB}^{''}(i,j)
\end{equation}
Using this relation, the final expressions for the visibility become:
\begin{equation}
\label{eq:VisXX}
V_{XX}(\phi)=\frac{X_1+X_2 \cos(\phi)}{1+X_3 \cos(\phi)}    
\end{equation}
\begin{equation}
\label{eq:VisXY}
   V_{XY}(\phi)=\frac{Y_1+Y_2 \sin(\phi+\chi_B)}{1+Y_3 \sin(\phi+\chi_B)} 
\end{equation}
where $\chi_B=\arg(\beta^*\beta^{'})-\arg(\alpha^*\alpha^{'})-\pi/2$ quantifies any experimentally induced deviation from orthogonality between the $X$ and $Y$ measurement bases. For compactness, the combinations of experimental parameters that appear repeatedly in the visibility expressions are grouped into the effective coefficients $X_i$
and $Y_i$, whose explicit forms are:
\begin{equation}
\label{eq:effective_coefficients}
\begin{split}
X_1&=\frac{J_1+\kappa_1L_1}{J_2+\kappa_1L_2},\quad X_2=K_1/J_2 ,\quad X_3=K_2/J_2\\
Y_1&=-\frac{J_1^{*}+\kappa_1L_1^{*}}{J_2^{*}+\kappa_1L_2^{*}}, \quad~Y_2=K_1^{*}/J_2^{*}, \quad ~Y_3=-K_2^{*}/J_2^{*} \\
K_{1(2)}&=2\kappa_2 |\alpha||\alpha^{'}|(a_1a_2\pm a_3a_4)(b_1b_2\pm b_3b_4) \\
K_{1(2)}^{*}&=2\kappa_2^{*} |\beta||\beta^{'}|(a_1a_2\pm a_3a_4)(b_1b_2\pm b_3b_4) \\
J_{1(2)}&=|\alpha|^2(a_1^2\mp a_3^2)(b_1^2\mp b_3^2)+|\alpha^{'}|^2(a_2^2\mp a_4^2)(b_2^2\mp b_4^2) \\
J_{1(2)}^{*}&=|\beta|^2(a_1^2\mp a_3^2)(b_1^2\mp b_3^2)+|\beta^{'}|^2(a_2^2\mp a_4^2)(b_2^2\mp b_4^2) \\
L_{1(2)}&=|\alpha|^2(a_2^2\mp a_4^2)(b_1^2\mp b_3^2)+|\alpha^{'}|^2(a_1^2\mp a_3^2)(b_2^2\mp b_4^2) \\
L_{1(2)}^{*}&=|\beta|^2(a_2^2\mp a_4^2)(b_1^2\mp b_3^2)+|\beta^{'}|^2(a_1^2\mp a_3^2)(b_2^2\mp b_4^2) \\
\kappa_1&=\frac{N_a}{N_t+N_a},\quad\kappa_2=\frac{N_t\gamma\nu}{N_t+N_a(1+L_2/J_2)}\\
\kappa_2^{*}&=\frac{N_t\gamma\nu}{N_t+N_a(1+L_2^{*}/J_2^{*})} \\
\end{split}
\end{equation}

We can fit the experimental dependence of $V_{XX(XY)}$ on $\phi$ using Eqs.~\eqref{eq:VisXX} and \eqref{eq:VisXY}. However, because $\phi$ is subject to uncontrolled fluctuations, it is more convenient to derive an expression that is independent of $\phi$: 
\begin{equation}
\label{eq:UxUy}
    u_X^2+u_Y^2-2u_Xu_Y\sin(\chi_B)=\cos^2(\chi_B),
\end{equation}
where $u_X=\frac{V_{XX}(\phi)-X_1}{X_2-X_3 V_{XX}(\phi)}$ and $u_Y=\frac{V_{XY}(\phi)-Y_1}{Y_2-Y_3 V_{XY}(\phi)}$.\\

Finally, we note that the ideal theoretical model discussed in Sec. \ref{sec:Theory and Protocol} is recovered as a special case of the above formalism. In the absence of channel loss ($\eta_A=\eta_B=1$), no accidental coincidences ($I_A=I_B=0$), no polarization mismatch ($|\alpha|=|\beta|=|\alpha^{'}|=|\beta^{'}|=1/\sqrt{2},~ \chi_B=0$), perfect interference ($\nu=1$), no interferometer asymmetries ($a_i^2=b_i^2=1/4,~\forall i$), and $\gamma=1$, the effective parameters reduce to $X_1=Y_1=X_3=Y_3=0$, $X_2=Y_2=1$. Consequently, Eqs.~\eqref{eq:VisXX} and \eqref{eq:VisXY} simplify to $V_{XX}=\langle X_A\otimes X_B\rangle=\cos(\phi)$, $V_{XY}=\langle X_A\otimes Y_B\rangle=\sin(\phi)$. Therefore, the RFI correlation parameter becomes $C=\sqrt{V_{XX}^2+V_{XY}^2}=1$, demonstrating that, in the ideal limit, the protocol is intrinsically insensitive to slow interferometric phase drifts.

\section{Comparison to existing literature}
\label{sec:appendix_comparison}
Table~\ref{tab:results} compares this experiment to other RFI-QKD demonstrations on laboratory-based or deployed links. Several state-of-the-art experiments were performed under laboratory conditions, which substantially reduce environmental perturbations. Even accounting for instabilities arising from the free-space link and single-mode fiber coupling, our C parameter remains high and is comparable to previous laboratory demonstrations. For a broader comparison with other QKD experiments, recent demonstrations using the standard BBM92 protocol are presented in Table \ref{tab:results2}. 

\begin{table*}[t]
  \centering
  \caption{Comparison between a selection of RFI-QKD experiments. $C$-parameters marked with $^\dagger$ are calculated on a scale of 0 to 2, unlike the definitions used in this paper. The value marked with * is not given with time series or uncertainty values, and not directly comparable to the other results.}
  \label{tab:results}
  \begin{tabular}{c|c|c|c|c|c}
         \hline
         Reference & RFI Protocol & Channel & Loss & $Q_Z$ & $C$  \\ \hline
         Chen \textit{et al.} 2020 \cite{chen:20} & P\&M 6-6 & 2\,km FSO & 20\,dB & 0.8\% & 1.66(11)$^\dagger$\\
         Tang \textit{et al.} 2022 \cite{tang:22} & P\&M 6-6 & 100\,km SMF (lab) & & 0.6\% & - \\
         Giacomin \textit{et al.} 2025 \cite{giacomin:25} & P\&M 3-state & 50\,km SMF (lab) & & - & 1.80(9)$^\dagger$ \\
         Chen \textit{et al.} 2026 \cite{chen:26} & P\&M 4-state & 7\,km FSO + 25--75\,km SMF (spool) & 25--36\,dB & 1.9--3.5\% & 0.83--0.89\\
         Fan \textit{et al.} 2026 \cite{fan:26} & P\&M 4-state & 7\,km FSO & 28--34\,dB & 1.3--1.7\% & 1* \\
         Fan \textit{et al.} 2026 \cite{fan:26} & P\&M 4-state & 50--250\,km SMF (lab) & 15--50\,dB& 3--5.8\% & 0.76--1* \\
         Tannous \textit{et al.} 2019 \cite{tannous:19} & ent. 6-4 & 2\,m PMF (lab) & & 1.0--1.4\% & 0.97(1)\\
         Tannous \textit{et al.} 2025 \cite{Tannous:25} & ent. 6-4 & 15\,m MMF (lab) & & 3.3\% & 0.898(3) \\
         Tannous \textit{et al.} 2025 \cite{Tannous:25} & ent. 6-4 & 6.5\,m FSO (lab) & & 8--12\% & 0.79(3) \\
         This work & ent. 6-4 & 1.7\,km FSO + 0.84\,km SMF & ~13...18\,dB &  4.9\%& 0.91(2)\\ 
         \hline
  \end{tabular}
\end{table*}
\begin{table*}[t]
  \centering
  \caption{Comparison between a selection of entanglement-based QKD experiments. Exact key rate values are not directly comparable, due to different experimental environments and calculation details.}
  \label{tab:results2}
  \begin{tabular}{c|c|c|c|c|c|c}
         \hline
         Reference & Protocol & Channel & Loss & $Q_Z$ & $Q_X$ & Key rate \\ \hline
         Pelet \textit{et al.} 2023 \cite{pelet:23} & time BBM92 & 50\,km SMF & 20.5\,dB & 4.7\% & - & 7\,kbps \\
         Steiner \textit{et al.} 2023 \cite{steiner:23} & time BBM92 & 12.3\,km SMF  (local) & 20.5\,dB & 3\% & - & 1\,kbps \\
         Krzic \textit{et al.} 2023 \cite{krzic:23} & pol. BBM92 & 1.7\,km FSO (@810\,nm) & ~20\,dB & $<$3.4\% & $<$3.4\% & 5.4 kbps\\
         This work & time RFI 6-4 & 1.7\,km FSO + 0.84\,km SMF & ~13...18\,dB & 4.9\% & 4.75\% & 4.8 kbps\\ \hline
  \end{tabular}
\end{table*}

\section{Free-space link description}
\label{sec:appendix_FSO}
\begin{figure}
    \centering
    \includegraphics[width=\linewidth]{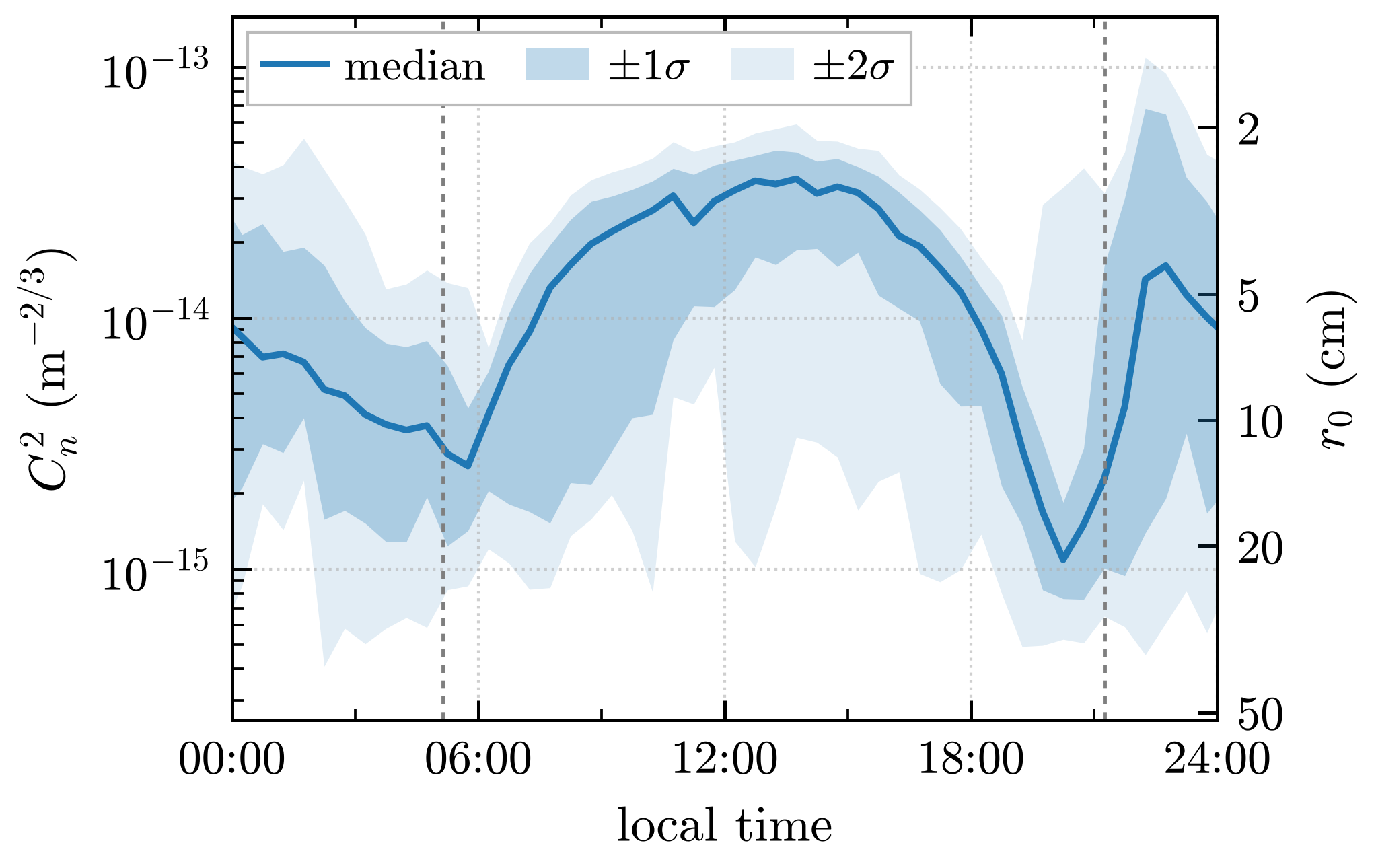}
    \caption{Atmospheric turbulence strength parameter $C_n^2$ and Fried parameter $r_0$ at $\lambda=1550\,$nm during a 2-week interval representative of conditions during the campaign. Data acquired using a Scintec BLS900 scintillometer, located adjacent to the telescopes.}
    \label{fig:scintillation}
\end{figure}
The free space link and its subsystems have previously been described in \cite{krzic:23,goy:2021,unger:2024}. Both measurements were recorded in daylight; Fig.~\ref{fig:0506} ran from 19:22 to 19:32 on 6th of May, and Fig.~\ref{fig:0508} from 15:59 to 16:03 CEST on the 8th of May 2026, respectively.
The turbulence strength was not recorded during the experiments, but previous measurements of the same optical path, using a Scintec BLS900 scintillometer, allow us to estimate the conditions during the measurements. Fig.~\ref{fig:scintillation} shows the median, $1\sigma$ and $2\sigma$ values for the turbulence strength parameter $C_n^2$ and Fried parameter $r_0$ at $1550\,$nm during comparable conditions. The Fried parameter is typically smaller than the receiver aperture (200\,mm), necessitating adaptive optics for efficient single-mode fiber coupling.

\section{Impact of Doppler effects on the $C$ parameter}
\label{sec:doppler_appendix}

We can model the impact of Doppler effects on our protocol by extending on our approach outlined in Supplementary Note \ref{sec: Model considering experimental imperfections}.
In all previous derivations, we assumed a slowly varying phase $\phi = \phi_A + \phi_B \approx const.$ during the estimation window $T$, which is justified for the slow drift against per-second evaluation of C, as shown in Fig.~\ref{fig:0506}. For long estimation windows or strong drift speeds, this is no longer the case. Phase shifts $\phi(t_k)$, evaluated at times $t_k$, act on the coincidence counts as
\begin{gather}
\label{eq:C_modified_doppler}
    \begin{aligned}
         C_{AB}(i,j)=\sum_{k=1}^{N_t\nu} &P_{AB}(i,j,\phi(t_k))+N_t(1-\nu)P_{AB}^{'}(i,j)\\
         &+N_aP_{AB}^{''}(i,j).
    \end{aligned}
\end{gather}
   
If we assume ideal splitting ratios and polarization control inside the FI ($a_i^2=b_i^2=1/4\quad\forall i, |\alpha|^2=|\alpha^{'}|^2=|\beta|^2=|\beta^{'}|^2=1/2$), then the effective coefficients of Eq.~(\ref{eq:effective_coefficients}) reduce to $X_2=Y_2=\kappa$ and $X_1 = Y_1 = X_3 = Y_3 = 0$, where $\kappa=\frac{N_t\gamma\nu}{N_t+2N_a}$. Hence, instantaneous visibilities read
\begin{gather}
    \begin{aligned}
      V_{XX}(\phi)&=\kappa\cos{\phi}\\
    V_{XY}(\phi)&=\kappa\sin{\phi}.  
    \end{aligned}
\end{gather}

We then substitute Eq.~(\ref{eq:C_modified_doppler}) into Eq.~(\ref{eq:visibility}), and find
\begin{gather}
    \begin{aligned}
        V_{XX}&=\frac{\kappa}{N_t\nu}\sum_k \cos\phi(t_k)=\kappa\langle\cos \phi(t)\rangle_T \\
        V_{XY}&=\frac{\kappa}{N_t\nu}\sum_k \sin\phi(t_k)=\kappa\langle\sin \phi(t)\rangle_T \\
        V_{XX} + iV_{XY} &= \kappa\langle e^{i\phi(t)}\rangle_T,
    \end{aligned}
\end{gather}
with $\langle f(t)\rangle_T = \frac{1}{N_t\nu} \sum_k f(t_k)$.

We can now calculate the reduced $C$ parameter as
\begin{gather}
    \begin{aligned}
        C_T&=\kappa|\langle e^{i\phi(t)}\rangle_T| \\
        &=C(\phi=0)|\langle e^{i\phi(t)}\rangle_T|.
    \end{aligned}
\end{gather}

\end{document}